\documentclass[aps, prl, reprint, twocolumn,longbibliography，groupedaddress]{revtex4-2}
\usepackage[T1]{fontenc}
\usepackage[utf8]{inputenc}
\usepackage{graphicx}
\usepackage{amsmath, amssymb, amstext, amsfonts, amsthm, braket,lipsum}
\usepackage{mathtools}
\usepackage{dsfont}
\usepackage{lineno}
\usepackage{graphicx}
\usepackage[dvipsnames]{xcolor}
\usepackage{float}
\usepackage{verbatim}
\usepackage{ragged2e}
\usepackage[caption=false, justification=justified]{subfig}
\DeclareCaptionJustification{justified}{\justifying}
\usepackage{placeins}
\usepackage{standalone}
\usepackage{tikz}
\usepackage{enumitem}
\usepackage{microtype}
\usepackage{subdepth}   
\usepackage{stix2} 
\usepackage[colorlinks=true, linkcolor = BlueViolet, citecolor = BlueViolet, urlcolor = BlueViolet]{hyperref}

\makeatletter

\definecolor{color1}{rgb}{0.0,0,1.0}

\definecolor{color2}{rgb}{0.7,0,0.2}

\definecolor{color3}{rgb}{0.85,0.40,0.05}

\definecolor{color4}{rgb}{0.25, 0.4, 0.7}

\newcommand{\pref}[2]{\hyperref[#1]{\ref{#1}(#2)}}

\renewcommand{\fnum@figure}{\textbf{\figurename~\thefigure}}

\def\frontmatter@thefootnote{%
  \ifcase\csname c@\@mpfn\endcsname
  \or\ensuremath{\dagger}%
  \or\ensuremath{\ddagger}%
  \fi}

\makeatother    

\begin{document}

\title{Quantum metrology with time-reversed interactions in Rydberg atom arrays}

\author{Qian Liang$^{*}$}
\author{Chenxi Huang$^{*}$}
\author{Mingsheng Tian$^{*}$}
\email{mmt6147@psu.edu}
\author{Ruiyu Li}
\author{Ethan Springhorn}
\author{Matthew A. Krebs}
\author{Bryce Gadway}
\email{bgadway@psu.edu}

\affiliation{Department of Physics, The Pennsylvania State University,
University Park, Pennsylvania 16802, USA}

\begin{abstract}
Many-body dynamics can generate quantum entanglement, yet the resulting complex correlations make this resource challenging to harness efficiently for quantum technologies.
Here, we realize time reversal of many-body dynamics in programmable arrays of dipolar-interacting Rydberg atoms by coherently switching between two spin encodings with opposite exchange interactions. As a metrological application, we show that reversing the dynamics prior to measurement enables access to additional signal information encoded in spin correlations. By characterizing both the signal response and its fluctuations, we demonstrate enhanced metrological sensitivity with reduced susceptibility to experimental imperfections.
Our work establishes reversible control of dipolar interactions as a tool for exploring quantum correlations and many-body dynamics in neutral atom arrays.
\end{abstract}

\maketitle
%%%%-----------------------------

% \subsection*{Introduction}

Many-body quantum correlations and entanglement are important resources for quantum technologies. A paradigmatic example is spin squeezing~\cite{kitagawa1993}, in which reduced collective-spin fluctuations enable sensitivity beyond the standard quantum limit (SQL).
Although commonly generated through collective interactions~\cite{pezze2018},
recent studies demonstrate that spin squeezing can also
emerge in various programmable systems with finite-range
interactions~\cite{perlin2020}, including atomic
systems~\cite{bornet2023,eckner2023,douglas2025,li2026c, Monika2023},
solid-state spin ensembles~\cite{wu2025,ono2026},
and polar molecules~\cite{holland2026}.
The scalability of spin squeezing in these settings has been connected to various interesting many-body phenomena,
including the tower of states associated with
$U(1)$ symmetry~\cite{comparin2022,comparin2022a,
roscilde2023,roscilde2023a},
spontaneous continuous symmetry breaking~\cite{block2024},
and critical dynamics~\cite{roscilde2024}.
However, considering the emergent higher-order spin correlations generated from many-body interactions and experimental imperfections from preparation and detection, direct linear spin measurements are typically unable to reach their fundamental sensitivity.

\begin{figure}[t]
    \centering
    \includegraphics[width=1\linewidth]{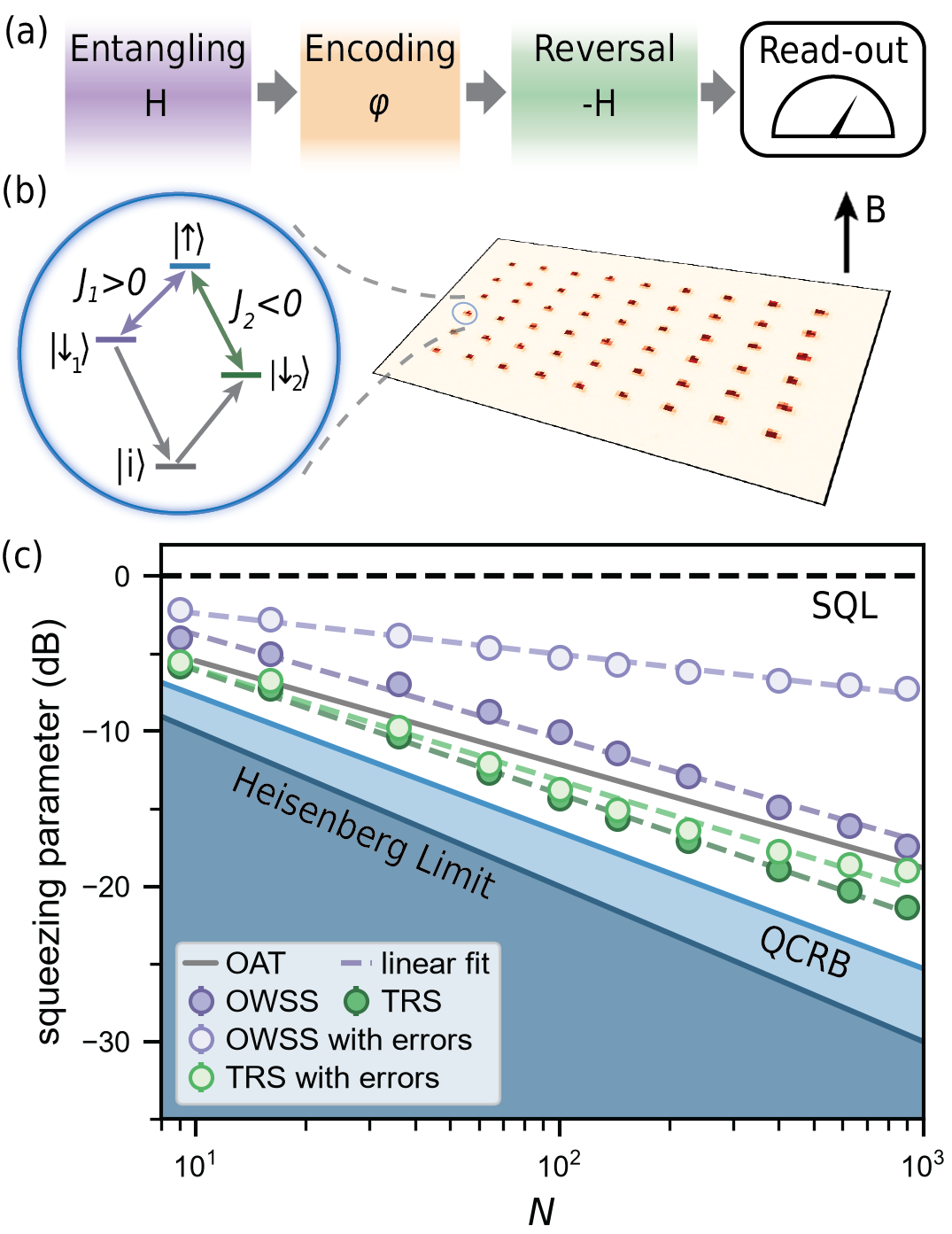}
    \caption{
\textbf{Time-reversal-enhanced metrology with dipolar
Rydberg interactions.}
(a)~Sketch of metrological protocol consisting of forward entangling dynamics,
signal encoding, reversed %interacting
evolution,
and collective-spin readout. 
(b)~Fluorescence image of the two-dimensional atom array (averaged over 100 shots), and Rydberg levels for implementing the forward and reversed dynamics (not in real energy scale). The magnetic field that defines the quantization axis is perpendicular to the atom array plane. We encode $\ket{62S_{1/2,\ +1/2}}$ as the $\ket{\uparrow}$ state, while two different Rydberg states $\ket{61P_{3/2,\ +1/2}}$ and $\ket{61P_{1/2,\ -1/2}}$ act as $\ket{\downarrow_{1,2}}$, respectively. 
Fast $\pi$-pulses transfer the population from $\ket{\downarrow_1}$ to $\ket{\downarrow_2}$ via an intermediate state $\ket{i}=\ket{61S_{1/2,\ +1/2}}$, switching the spin-exchange interaction with $\ket{\uparrow}$ from $J_1>0$ to $J_2<0$, thereby enabling reversal dynamics.
(c)~Numerical results of optimized squeezing parameter versus
system size for the two-dimensional square-lattice dipolar XY model.
Purple and green symbols denote one-way spin squeezing
(OWSS, $t_2=0$) and time-reversal squeezing
(TRS, $t_2=t_2^{\rm opt}$), respectively.
Points in faded color include experimental preparation and detection efficiencies (see Methods).
Reference lines indicate one-axis-twisting (OAT; solid gray line) scaling,
the standard quantum limit (SQL; dashed black line), the Heisenberg limit (dark blue line),
and the quantum Cramér--Rao bound (QCRB; light blue line).}
\label{fig1}
\end{figure}

Time reversal provides a way to address this readout problem.
After a weak signal is encoded in an entangled probe,
reversed dynamics convert it into a measurable collective
response~\cite{davis2016,frowis2016,macri2016,nolan2017,schulte2020}.
A final linear spin measurement then corresponds to an
effective nonlinear observable of the probe before
readout, providing access to correlations beyond those
captured by direct linear measurements~\cite{gessner2019,baamara2021}.
In Fig.~\ref{fig1}, we demonstrate its advantages in two manifolds:
First, it substantially improves the accessible metrological scaling.
For the two-dimensional dipolar XY model, direct linear readout exhibits the
finite-size scaling of Wineland squeezing parameter $\xi^2\sim \smash[t]{N^{-2/3}}$ 
\footnote{In the thermodynamic limit, the scaling approaches $\xi_{\rm opt}^2\sim \smash[t]{N^{-2/5}}$~\cite{block2024}, whereas for finite sizes with $N<1000$, it exhibits scaling similar to that of the all-to-all case.}, 
whereas optimized
time-reversal readout improves this to $\sim \smash[t]{N^{-4/5}}$.
Second, the protocol exhibits resilience to realistic experimental imperfections, including state-preparation and detection errors, substantially relaxing the readout requirements for accessing
%the
quantum enhanced sensitivity.
%regime.
Experimental demonstrations have largely used collective
interactions in Bose--Einstein condensates~\cite{linnemann2016,mao2023} and cavity-mediated spin interactions~\cite{hosten2016,li2023,colombo2022}, with recent extensions to signal amplification in dipolar NV ensembles~\cite{gao2025}.
Extending time-reversed dynamics to programmable platforms with finite-range interactions could enable further exploitation of many-body correlations for quantum metrology.

\begin{figure*}
    \centering
    \includegraphics[width=0.98\linewidth]{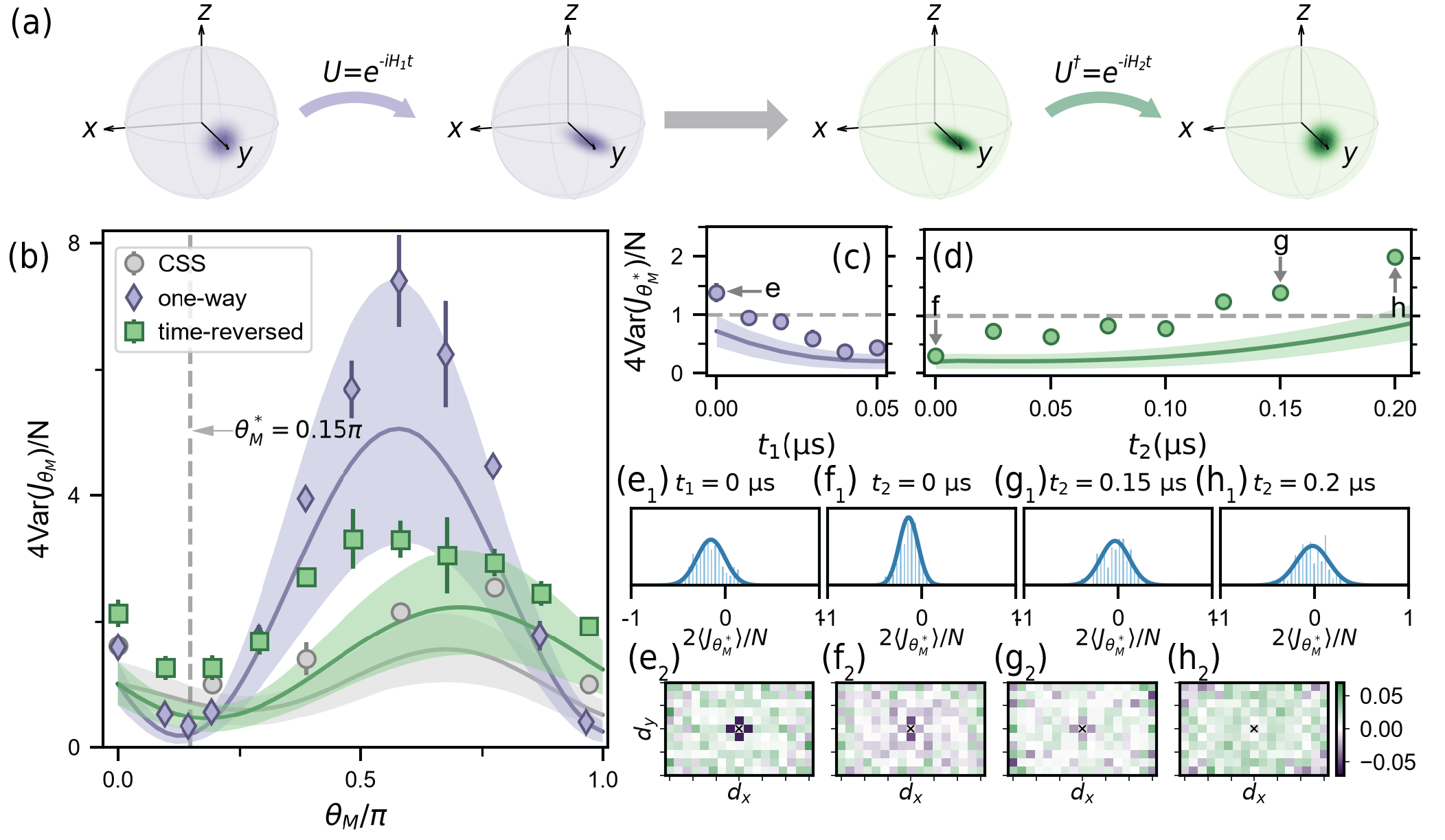}
    \vspace{-8 pt}
    \caption{
\textbf{Reversal of interaction-generated quantum squeezing.}
(a)~Visualization of the squeezing and reversed dynamics using the Husimi-Q distribution on the Bloch sphere. 
The initial spin distribution is squeezed under the evolution ${U}$ generated by ${H}_1$, followed by the reversed evolution ${U}^\dagger$ implemented using ${H}_2$. Purple and green spheres denote the $\{\ket{\uparrow},\ket{\downarrow_1}\}$ and $\{\ket{\uparrow},\ket{\downarrow_2}\}$ pseudo-spin encodings used for the squeezing and reversed dynamics, respectively.
(b)~Normalized spin-variance versus measurement angle $\theta_M$ on the $xz$ plane for the coherent spin state, one-way squeezing state, and time-reversed state, where
${J}_{\theta_M}={J}_z\cos\theta_M-{J}_x\sin\theta_M$. The solid lines represent numerical simulations, while shaded bands indicate uncertainties arising from finite measurement time and fluctuations due to preparation and detection error. 
(c)~Variance at $\theta_M^\ast$ versus forward evolution
time $t_1$ for $t_2=0$.
(d)~Variance versus reversed evolution time $t_2$ for
$t_1=50~\mathrm{ns}$.
(e-h)~Corresponding distributions of
collective spin observables ($\text{e}_1$-$\text{h}_1$) and separation-resolved spin correlations ($\text{e}_2$-$\text{h}_2$) for different evolution times $t_1$ and $t_2$. Error bars are the standard deviation of the mean for 3 repeated experiments, each with 50 shots.
}
    \label{fig2}
\end{figure*}

\begin{figure*}[tb]
    \centering
    \includegraphics[width=1\linewidth]{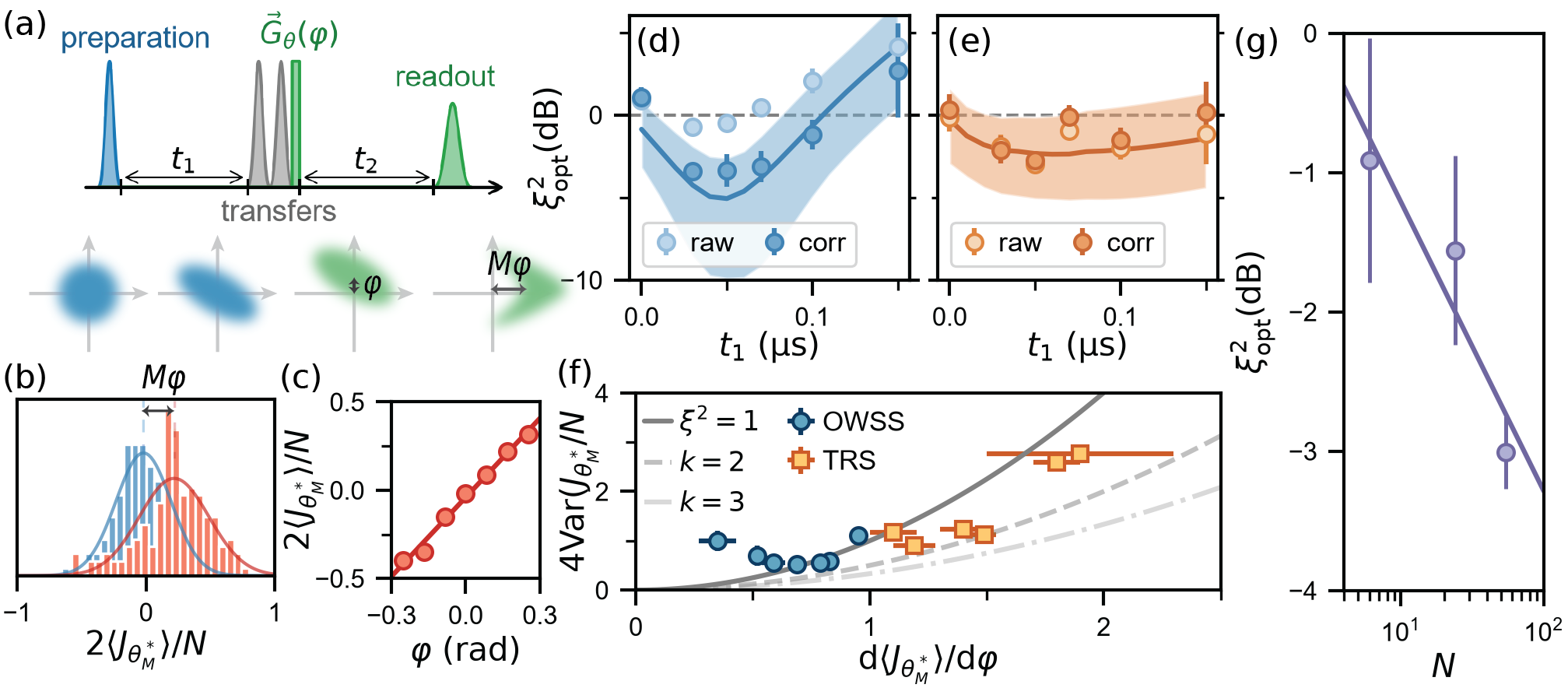}
    \caption{
\textbf{Time-reversal-enhanced metrological readout.}
(a)~Experimental sequence and corresponding dynamics to measure the squeezing parameter. The sequence is composed of a preparation pulse, free evolution under $H_1$ for time $t_1$, state transfer pulses, signal encoding $\vec{G}_{\theta}(\phi)$, reversed evolution for $t_2$, and collective-spin readout. The magnified signal from the readout is denoted as $M\varphi$ here.
(b)~The distribution of collective spins at $\phi=0$ (blue) and $\phi=0.168$ (red) at $t_1=50~\mathrm{n s}$ and $t_2=0.2~\mathrm{\mu s}$ with $\theta_M=0.25\pi$. 
(c)~Signal response $\langle J_{\theta_M^*}\rangle$
versus the encoded rotation $\phi$ after error correction. $t_1, t_2$ and $\theta_M^*$ are the same as (b).
The solid line is a linear fit used to extract
$\partial_\phi\langle J_{\theta_M}\rangle$.
(d)~Optimized squeezing parameter versus $t_1$ for
one-way squeezing ($t_2=0$), with optimized $\theta_M$.
(e)~Same for time-reversal readout, with
$t_2$, $\theta_G$, and $\theta_M$ optimized at each $t_1$.
Symbols labeled ``raw'' and ``corr'' denote directly measured and detection-corrected results, respectively.
Solid lines and the shaded band are numerical simulations and their uncertainties.
(f)~Parametric plot of measurement fluctuations vs.
the signal-response slope. The solid line denotes the SQL, $\xi^2=1$, while dashed lines indicate bounds for entanglement depth $k$; data below the $k$-th bound certify at least $(k+1)$-particle entanglement for the state before encoding.
(g)~Squeezing parameter vs. system size for time-reversal readout, with $t_1$, $t_2$, $\theta_G$, and $\theta_M$ optimized independently for each array size. The solid line is a linear data fit to guide the eye. Error bars of the measured observables of $\langle J_{\theta_M}\rangle$ and $\text{Var}(J_{\theta_M})$ are the standard deviation of the mean for 3 repeated experiments. Error bars of the slope are obtained from linear fits.
}\label{fig3}
\end{figure*}

\medskip
\noindent
\textbf{Results}\\
Here, we realize reversible many-body dynamics in dipolar Rydberg atom arrays~\cite{matt,huang2026}.
Specifically, we perform the experiments with defect-free arrays of up to $N~=~6\times9$ $^{87}\mathrm{Rb}$ atoms arranged on a square lattice in the $xy$ plane [Fig.~\pref{fig1}{b}]. A magnetic field $B_z=75~\mathrm{G}$ applied along the $z$ direction, perpendicular to the array, defines the quantization axis. To realize the forward squeezing and reversed interaction dynamics, we employ two sets of pseudo-spin states that share the spin-up state $\ket{\uparrow}=\ket{62S_{1/2},m_j=+1/2}$, but use different spin-down states, $\ket{\downarrow_1}=\ket{61P_{3/2},m_j=+1/2}$ and
$\ket{\downarrow_2}=\ket{61P_{1/2},m_j=-1/2}$. An additional Rydberg state $\ket{i} = \ket{61S_{1/2}, m_j = +1/2}$ outside the pseudo-spin manifolds serves as an intermediate state for transferring population between $\ket{\downarrow_1}$ and $\ket{\downarrow_2}$. Microwave fields resonant with the corresponding Rydberg transitions are used to implement global single-spin rotations and population
transfers. Before the squeezing dynamics, the atoms are globally excited from the ground state to the Rydberg state $\ket{\uparrow}$ using stimulated Raman adiabatic passage (STIRAP), with the reverse process used for de-excitation and detection at the end of the experimental sequence.

Within the Rydberg manifold, resonant dipolar interactions give rise to long-range spin-exchange interactions. For the two pseudospin encodings, the spin Hamiltonians are
\begin{equation}
{H}_{1,2} = \frac{J_{1,2}}{2} \sum_{i<j} \frac{a^3}{R_{ij}^{3}}
\left(
{\sigma}_i^x{\sigma}_j^x + {\sigma}_i^y{\sigma}_j^y
\right),
\label{eq:Hforward}
\end{equation}
where $\sigma_i^{x,y}$ are Pauli operators acting on atom $i$, $R_{ij}$ is
the distance between atoms $i$ and $j$, and $a=15~\mathrm{\mu m}$ is the lattice spacing. 
The two spin encodings realize interactions of opposite sign~\cite{li2023a,geier2024}, with $J_1/h=1.05~\mathrm{MHz}$ and $J_2/h=-0.35~\mathrm{MHz}$. The system is governed by $H_1$ during the initial squeezing dynamics, while evolving with $H_2$ in the reversed dynamics after transferring the population from $\ket{\downarrow_1}$ to $\ket{\downarrow_2}$ with fast microwave $\pi$-pulses.

We first characterize the squeezing and reversed dynamics to calibrate the system and validate our implementation of the time-reversal protocol. As illustrated in Fig.~\pref{fig2}{a}, we initialize the atoms in $\ket{\uparrow}$ and apply a global $\pi/2$ pulse to prepare a coherent spin state (CSS) oriented along $+y$ direction. Evolution under ${H}_1$ generates correlations between the atoms and transforms the CSS into a spin-squeezed state. We then transfer the population from $\ket{\downarrow_1}$ to $\ket{\downarrow_2}$ using fast $\pi$ pulses, thereby reversing the sign of the spin-exchange interaction. The Rabi frequencies of the transfer pulses are much larger than the relevant interaction strengths, minimizing interaction-induced dynamics during the transfer (See details in Methods). Subsequent evolution under ${H}_2$ reverses the squeezing dynamics, driving the system back to the initial CSS, ideally.

To quantify the squeezing dynamics in the forward and subsequent reversed evolution, we use the collective-spin fluctuations that are perpendicular to the mean spin direction. Specifically, we define a collective spin quadrature
$
{J}_{\theta_M}
=
{J}_z\cos\theta_M-{J}_x\sin\theta_M,
$
with $\theta_M$ denoting the measurement angle in the $xz$ plane, and characterize its properties through normalized variance $4\,\mathrm{Var}({J}_{\theta_M})/N$. For the ideal CSS, $4\,\mathrm{Var}({J}_{\theta_M})/N = 1$ for all measurement angles. In the experiment, we apply an additional global pulse along $y$-axis to rotate the spin states prior to measurement. The duration of this detection pulse determines the measurement angle $\theta_M$.
The resulting angular dependence of the normalized spin variance is shown in Fig.~\pref{fig2}{b}. The forward evolution under ${H}_1$ produces apparent squeezed and anti-squeezed quadratures, with the minimum variance occurring at $\theta_M^*$. Following the reversed evolution under ${H}_2$, the angular dependence is substantially reduced and the variance approaches that of the initial CSS, demonstrating the reversal of the squeezing dynamics. Both the measured initial CSS and the state after reversed evolution deviate from the ideal angle-independent variance, which we attribute primarily to interaction-induced dynamics during the global rotation and population transfer pulses.

To further characterize the reversal, we track the normalized variance along the squeezed direction $\theta_M^*$ as a function of the forward and reversed evolution times. Figure~\pref{fig2}{c} shows the enhancement of squeezing with increasing forward evolution time $t_1$. In Fig.~\pref{fig2}{d}, we fix $t_1=0.05~\mu\mathrm{s}$ and vary the reversed evolution time $t_2$. The corresponding spin-projection distributions at certain evolution times are shown in Figs.~\pref{fig2}{$\text{e}_1$-$\text{h}_1$}. Since the interaction strengths satisfy $J_1\simeq-3J_2$, the accumulated dynamics are approximately canceled at $t_2\simeq3t_1$, where the variance returns close to that of the initial CSS. Beyond the reversal point, continued evolution under $H_2$ further broadens the spin-projection distribution, resulting in anti-squeezing.
Microscopically, collective spin squeezing arises from correlations between individual atoms. 
Figures.~\pref{fig2}{$\text{e}_2$-$\text{h}_2$} show the corresponding connected spin--spin correlations, defined by
$
C_{ij}
=
\langle {s}_i{s}_j\rangle
-
\langle {s}_i\rangle
\langle {s}_j\rangle,
$
where
$
{s}_i
=
({\sigma}_i^z\cos\theta_M
-{\sigma}_i^x\sin\theta_M)/2.
$
In contrast to collective-spin models with uniform all-to-all interactions, where pair correlations are spatially uniform, the squeezing generated in short-time dynamics by dipolar interactions mainly comes from its short-range correlations.

\begin{figure}[t]
    \centering
    \includegraphics[width=1\linewidth]{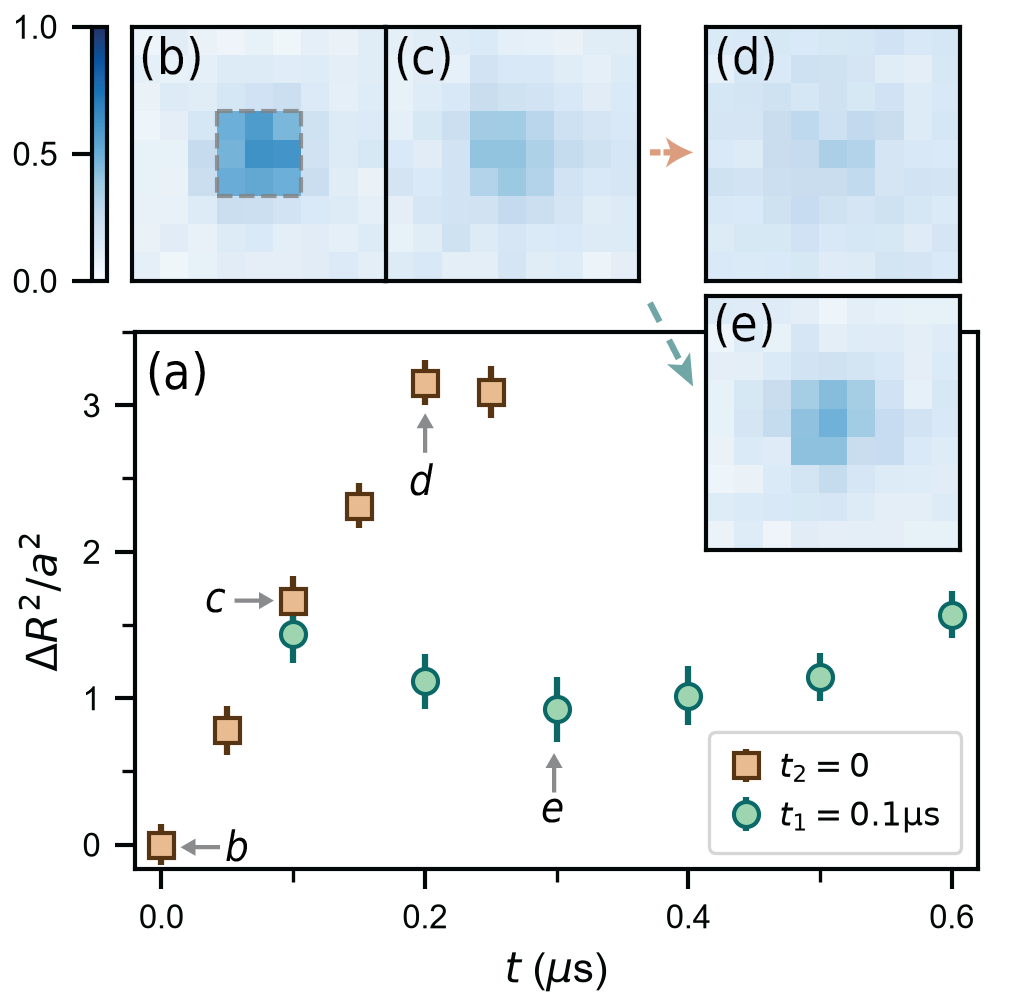}
    \caption{
\textbf{Spatial spreading and refocusing.
}
(a)~Spatial spreading of the excitations during the dynamics.
Yellow squares show the one-way forward-only evolution ($t_2=0$), while green circles show
the reversed dynamics after $t_1=0.1\,\mu{\rm s}$.
(b-e)~Averaged excitation distribution at specific evolution times (over $\sim$200 shots), showing the spreading of the initially excited central $3\times3$ region in a $9\times9$ array and its partial refocusing under time reversal. Error bars are obtained from bootstrapping of 200 shots.
}
    \label{fig4}
\end{figure}

\medskip
\noindent
\textit{Time-reversal enhanced metrology.---}
A metrological protocol can be implemented by encoding a weak signal between the forward and reversed evolutions [Fig.~\pref{fig3}{a}]. The forward evolution first prepares a squeezed state, followed by signal encoding through $R_{\theta_G}(\phi)=e^{-i\phi J_{\theta_G}}$, with $J_{\theta_G}=J_z\cos\theta_G-J_x\sin\theta_G$. The subsequent reversed evolution process converts the encoded rotation into a collective response. The corresponding metrological sensitivity is characterized by the effective squeezing parameter, determined by both the signal response and measurement variance, 
\begin{equation}
    \xi^2=\frac{N\operatorname{Var}({J}_{\theta_M})_{\phi=0}}
{|\partial_\phi\langle {J}_{\theta_M}\rangle|_{\phi=0}^2}.
\end{equation}
Here $\xi^2<1$ corresponds to sensitivity beyond the SQL. The response slope is obtained from the measurement of $\langle J_{\theta_M}\rangle$ at a series of phase shifts $\phi$ near zero (as shown in Fig.~\pref{fig3}{c}), while the variance is measured at $\phi=0$.

For the direct readout with one-way spin squeezing ($t_2=0$), the optimal encoding and measurement axes are orthogonal, giving a response magnitude $|\partial_\phi\langle {J}_{\theta_M}\rangle|=|\langle J_y\rangle|$~\cite{wineland1994}. Squeezing dynamics therefore weakens its signal response due to the reduction in spin polarization, and the enhanced sensitivity comes from the measurement variance~\cite{supp}.
In contrast, the reversed interaction before readout transforms the measurement observable into an effective high-order observable (i.e., $e^{iH_2 t_2} J_{\theta_M}e^{-iH_2 t_2}$), which amplifies the response signal, as shown in Fig.~\pref{fig3}{a,b}. 
By independently tuning the reversal time $t_2$, encoding angle $\theta_G$, and measurement angle $\theta_M$, we can optimize the signal response relative to the measurement fluctuations, thereby improving overall phase sensitivity.

In the experiment, several imperfections affect both the many-body dynamics and the final readout (See Methods), limiting the accessible metrological gain. Figures~\pref{fig3}{d} and \pref{fig3}{e} compare the directly observed and error-corrected squeezing parameters for the one-way and time-reversal readout~\cite{supp}. For the one-way readout, the correction produces a substantial
enhancement of the inferred sensitivity [Fig.~\pref{fig3}{d}]. In contrast, the raw and corrected results remain much the same for the time-reversal protocol [Fig.~\pref{fig3}{e}]. There are two reasons for this robustness: first, unbiased detection noise leaves the mean-spin response unchanged; second, the amplified signal response increases the denominator in the error-propagation formula, thereby reducing the contribution of detection noise to the phase sensitivity.

We also examine the system-size dependence of the optimized sensitivity for the time-reversal readout~[Fig.~\pref{fig3}{g}] in $N=2\times3,~4\times6,~6\times9$ atom arrays. For each system size, the full protocol is independently optimized over the forward and reversed evolution times $t_1$ and $t_2$, together with the encoding and measurement axes $\theta_G$ and $\theta_M$. 
The sensitivity improves with increasing system size, indicating scalable spin squeezing over the experimentally accessible range. Simulations for larger arrays [Fig.~\pref{fig1}{c}] further suggest that the enhanced sensitivity and robustness to experimental imperfections persist at larger system sizes, motivating further studies with larger arrays.

\medskip
\noindent
\textit{Time-reversed spatial dynamics.---}
Furthermore, the same time-reversal framework also applies to spatial many-body dynamics. In Fig.~\ref{fig4}, we initialize excitations within the central $3\times3$ region of a $9\times9$ array and follow their subsequent spreading under the dipolar XY model [Eq.~(\ref{eq:Hforward})]. This spatial spreading dynamics can be characterized by the change of the mean-square distance $\Delta R^2$, where
\begin{equation}
\begin{aligned}
R^2(t) &= \frac{\sum_i n_i(\mathbf{r}_i-\mathbf{r}_{\mathrm{cm}})^2}{\sum n_i},  \\
\Delta R^2(t) &= R^2(t) - R^2(t=0).
\end{aligned}
\end{equation}
Here, $\mathbf{r}_{\mathrm{cm}}=(\sum_i n_i \mathbf{r}_i)/(\sum_i n_i)$ is the center-of-mass position. Excitations rapidly spread during the forward evolution and then refocus towards their initial distribution if the interaction-reversed process is applied, as shown in Fig.~\pref{fig4}.

\medskip
\noindent
\textbf{Discussion}\\
In conclusion, we have implemented reversible dipolar exchange dynamics in Rydberg atom arrays and used the reversed evolution to read out interaction-generated quantum correlations. By measuring both the collective-spin response and its fluctuations, we demonstrate quantum-enhanced sensitivity with robustness to preparation and detection noise.
Beyond the collective observables used for metrology, spatially resolved measurements reveal the structure of spin correlations and the spreading and partial refocusing of excitations, offering access to microscopic dynamics. Our work establishes time-reversal control as an experimental tool for investigating how quantum correlations develop and propagate in nonequilibrium spin systems.

Looking ahead, the same
echo framework can also be used to probe information propagation.
By introducing a controlled perturbation between forward and reversed evolution and measuring the recovered spin polarization along its initial direction, the same protocol can provide access to an out-of-time-order correlator (OTOC)~\cite{mullenbach2026}. OTOCs and the associated probing of quantum chaos and information scrambling~\cite{yan2020,swingle2018,swingle2016} have been extensively explored in programmable quantum simulators, including trapped ions~\cite{garttner2017,landsman2019}, superconducting circuits~\cite{Mi2021,abanin2025}, cold atoms~\cite{liang2025,xiang2026}, solid-state spin~\cite{li2026}, and nuclear magnetic resonance systems~\cite{li2017,wei2019,zhang2025}, but remain much less explored in dipolar-interacting Rydberg arrays. 
This platform therefore provides a complementary setting to study information propagation and scrambling in dipolar many-body systems.
This direction is also particularly relevant to the squeezing dynamics studied here. 
Squeezing in the dipolar interaction-driven system at short times is built predominantly from short-range correlations, which progressively spread to larger distances during the many-body dynamics, providing an interesting connection to information propagation. 
Measurements of operator spreading and scrambling may therefore offer a microscopic perspective on how such correlations develop and ultimately contribute to many-body quantum sensing~\cite{chu2023,shi2024,kobrin2024,wysocki2026,gao2025,li2026}.

\medskip
\noindent
\textbf{Note}\\
We note that during the preparation of this manuscript we became aware of related experiments on dipolar Rydberg atom arrays in the group of Christian Groß.

\medskip
\noindent
\textbf{Acknowledgements}\\
We thank Kaden Hazzard and Jun Ye for helpful conversations.
This material is based upon work supported in part by the AFOSR MURI program under agreement number FA9550-22-1-0339, by the National Science Foundation under grant No.~2438226, and by the Gordon and Betty Moore Foundation, grant DOI 10.37807/GBMF13778.
GPT-5 was used for text polishing; all content was reviewed and verified by the author(s).

\noindent
$^{*}$Q. Liang, C. Huang, and M. Tian contributed equally to this work.

\bibliography{ref}

\clearpage

\noindent
{\Large\textbf{Methods}}
\bigskip

\noindent
\textbf{Experimental Methods}
\\
Our experiment is implemented with our $^{87}$Rb atom tweezer array platform~\cite{matt,huang2026}.
After being sorted into a $N=6\times9$ pattern, the atoms are excited to the $62S_{1/2}, m_j=1/2$ Rydberg state via stimulated Raman adiabatic passage (STIRAP). We apply reverse STIRAP after a $5~\mu \text{s}$ experimental window to bring atoms from $62S_{1/2}, m_j=1/2$ back to the ground state and then take a fluorescence image.

\vspace{5 pt}

\noindent
\textbf{Microwave sequences.} The encoded spin states of $\ket{\uparrow}$, $\ket{\downarrow_1}$, $\ket{\downarrow_2}$, and $\ket{i}$ are coupled by global microwaves. To prepare the initial CSS, a fast microwave pulse with a Rabi rate of $2\pi\times18.58~\text{MHz}$ and duration of $0.0135~\mu\text{s}$ that couples $\ket{\uparrow}$ and $\ket{\downarrow_1}$ is implemented. The transfer pulses deliver population from $\ket{\downarrow_1}$ to $\ket{\downarrow_2}$ in two $\pi$ pulses of duration $0.0317~\mu\text{s}$ and $0.034~\mu\text{s}$. For the readout of $J_{\theta_M}$, the phase of the readout pulse is shifted by $\pi/2$ relative to the initial preparation microwave. The readout angle is determined by the pulse duration, where the Rabi frequency is set at $2\pi\times8.23~\text{MHz}$ in the experiment to achieve a relatively high resolution of $\theta_M$. To measure $|J_y|$ for the one-way squeezing parameter, we use a $\pi/2$ readout pulse but with the same phase as the preparation pulse.
In the time-reversal squeezing parameter measurement, an extra perturbation pulse to encode a small signal $\varphi$ is applied, which is an $X$-pulse with a detuning $\Delta$ from the resonant transition frequency, and $\theta_G=\arctan(\Omega/\Delta)$ ($\Omega=2\pi\times2.43~\text{MHz}$ is the Rabi frequency). All of the preparation pulses, transfer pulses, and readout pulses are Blackman-shaped pulses while the perturbation pulse is square-shaped. Details of introducing the detuned microwave pulse can be found in the Supplemental Materials~\cite{supp}.

\vspace{5 pt}

\noindent
\textbf{Freezing pulse before detection.} In the measurement of spatial correlations in Fig.2($\rm{e}_2-\rm{h}_2$), we apply a freezing pulse before the readout pulse to freeze the dynamics. Specifically, we transfer the population from $\ket{\downarrow_{1,2}}$ to the intermediate state $\ket{i}$, which shares a very small van del Waals interaction with $\ket{\uparrow}$ ($\sim0.09~\text{MHz}$). A similar freezing pulse is also applied in the spatial spreading experiment of Fig.~4. We use the Blackman-shaped pulse for these freezing pulses with a Rabi frequency of $\sim2\pi\times18~\mathrm{MHz}$.

\vspace{5 pt}

\noindent
\textbf{Local control of atoms.} To locally excite the center $3\times3$ sites, we implement local laser addressing with $1013~\text{nm}$ wavelength light detuned by $160~\text{MHz}$ from the $|6P_{3/2}, m_j=3/2\rangle$ to $|62S_{1/2}, m_j=1/2\rangle$ transition. The addressing light provides a light shift of $\sim2\pi\times2~\text{MHz}$ to the $\ket{\uparrow}$ state. To generate the initial pattern in Fig.~4(b), we first apply a global $\pi/2$ pulse coupling $|62S_{1/2},m_j=1/2\rangle$ and $|60P_{3/2},m_j=1/2\rangle$, which makes a superposition between these two Rydberg states. Then, brief application of the 1013~nm light causes the addressed atoms to undergo precession by a $\pi$ phase shift.
When a second $\pi/2$ pulse is applied, the unaddressed atoms are rotated to the $|60P_{3/2},m_j=1/2\rangle$ state, whereas
the addressed atoms return to the $\ket{\uparrow}$ state.
A series of fast $\pi$-pulses then transfer the population at unaddressed sites to $\ket{\downarrow_1}$ through the intermediate state $\ket{i}$.

\vspace{5 pt}

\noindent
\textbf{Experimental imperfections}
\\
Experimental imperfections can lead to deviations between the resulting data and theoretical predictions. Due to the finite STIRAP efficiency, approximately $8\%$ of the atoms remain in the ground state rather than being excited to the $|62S_{1/2},m_j=1/2\rangle$ Rydberg state. These atoms can subsequently be detected during imaging, introducing errors in the measured populations and their fluctuations. Although the Rydberg-state lifetimes are considerably longer than the experimental duration (approximately $5~\mu\mathrm{s}$ between the initial and reverse STIRAP pulses), we also account for a small decay probability of $\eta_{\mathrm{dc}}\approx1\%$ for all Rydberg states. The reverse STIRAP efficiency is estimated to be approximately $90\%$. In addition, the optical tweezer traps are switched off before Rydberg excitation and restored after the reverse STIRAP, resulting in a recapture efficiency of $\eta_{\mathrm{cap}}\approx92\%$. We incorporate these preparation and detection imperfections into our data analysis~\cite{supp}.

Although the global microwave transfer pulses are designed to be sufficiently fast to mitigate unwanted interaction effects, our results indicate that interactions during these pulses remain non-negligible.

Beyond preparation and detection errors, the experiment is subject to additional imperfections, including
thermal disorder of the atom positions
and spatial inhomogeneities in the optical tweezer potentials and microwave fields. These effects are difficult to calibrate, and therefore are not included in our numerical simulations.

\vspace{5 pt}

\noindent
\textbf{Numerical methods}

\noindent
We use the discrete truncated Wigner approximation (DTWA)~\cite{schachenmayer2015} in this work to simulate the collective spin dynamics, which has been shown to give high-accuracy results in short-time dynamics in a two-dimensional spin model with power-law interactions~\cite{muleady2023}.  
In Fig.~1, we consider a perfect excitation without disorder, and the preparation and detection imperfections are used based on experimental parameters.
Each point uses $10000\times 10$ trajectories.
The error bar, which is smaller than the point size, is obtained from the 10 repetitions.  
In Figs.~2 and~3, we include the interactions in numerical simulation during preparation, transfer, and readout pulse processes.
Imperfect excitation is also considered with finite excitation efficiency $\eta_{\rm exc}=92\%$, where we randomly sample $100$ spatial configurations of successfully excited atoms and average over $1000$ trajectories per configuration. Observables are normalized by the number of excited atoms. 
The uncertainty bands come from finite measurement times and fluctuations of the preparation and detection errors ($\pm 2\%$).

\end{document}

\makeatletter
\def\frontmatter@thefootnote{%
  \ifcase\csname c@\@mpfn\endcsname
  \or\ensuremath{\dagger}%
  \or\ensuremath{\ddagger}%
  \fi}
\makeatother

\title{
Supplemental Material for
``Quantum metrology with time-reversed interactions in Rydberg atom arrays''
}

\author{Qian Liang$^{*}$}
\author{Chenxi Huang$^{*}$}
\author{Mingsheng Tian$^{*}$}
\email{mmt6147@psu.edu}
\author{Ruiyu Li}
\author{Ethan Springhorn}
\author{Matthew A. Krebs}
\author{Bryce Gadway}
\email{bgadway@psu.edu}

\affiliation{
Department of Physics, The Pennsylvania State University,
University Park, Pennsylvania 16802, USA
}

\maketitle

\setcounter{equation}{0}
\renewcommand{\theequation}{S\arabic{equation}}

\setcounter{figure}{0}
\renewcommand{\thefigure}{S\arabic{figure}}

\tableofcontents

\section{State preparation and detection errors}

Imperfections in state preparation and detection can lead to deviations between the measured results and theoretical predictions. To account for these effects, we independently calibrate the excitation, de-excitation, recapture, and decay probabilities and use them to correct the measured outcomes in the main text.

After being loaded into optical tweezers, the atoms are excited to the Rydberg states $\ket{\uparrow}$ with the excitation efficiency $\eta_{\rm exc}=0.92$, while the de-excitation efficiency, $\eta_{\rm dx} = 0.9$, describes the probability of transferring atoms in $\ket{\uparrow}$ back to the ground state $\ket{g}$. There is a recapture efficiency $\eta_{\rm cap} = 0.92$ for recapturing and detecting atoms in $\ket{g}$ after the experimental window, during which the tweezers are switched off. This part of atom loss comes from a combination of imaging survival, sorting fidelity, vacuum loss, and simple recapture failure due to finite temperature. The estimated probability of Rydberg-state decay during the experimental sequence is $\eta_{\rm dc}=0.01$. Following the de-excitation, strong microwaves are applied at ${\sim}5.1~\mathrm{GHz}$ to ionize any remaining Rydberg atoms and prevent further errors due to decay.

In the experiment, we can directly measure the number of bright atoms $N_b$ and its variance $\text{Var}(N_b)$ from the fluorescence image.
However, due to experimental imperfections, the relevant collective spin observable cannot be directly obtained from $N_b$. Specifically, a normalized observable (collective spin imbalance) is defined by 
\begin{equation}
\frac{2\langle J_z\rangle}{N\eta_{\rm exc}} =
\frac{\langle N_\uparrow-N_\downarrow\rangle}{N\eta_{\rm exc}}.
\end{equation}
Here $N$ is the total atom number, $N_\uparrow$ ($N_\downarrow$) is the atom number in the $\ket{\uparrow}$ ($\ket{\downarrow}$) Rydberg state, and the corresponding collective spin observable
$
J_z=(N_\uparrow-N_\downarrow)/2
$ is normalized by  $N\eta_{\rm exc}$. Inspired by the approach to correcting measurement errors in Ref.~\cite{bornet2023}, we derive corrections to the magnetization and its variance in the following subsections.

\subsection{Magnetization error}
To analyze the related error, we define the state-dependent bright-detection probabilities $q_g,~q_\uparrow,~q_\downarrow$. Specifically, $q_g = \eta_{\rm cap} = 0.92$ is the probability that a ground-state atom is recaptured and detected as bright. For atoms in the Rydberg states, the corresponding bright-detection probabilities are $q_\uparrow = (\eta_{\rm dx}+(1-\eta_{\rm dx})\eta_{\rm dc})\eta_{\rm cap} = 0.82892$ (indicating the probability of detecting atoms in $\ket{\uparrow}$), and $q_\downarrow = \eta_{\rm dc}\eta_{\rm cap} = 0.0092$ (indicating the probability of detecting atoms in $\ket{\downarrow}$).
Therefore, the measured bright atom number is given by,
\begin{equation}
N_b=q_gN_g+q_\uparrow N_\uparrow+q_\downarrow N_\downarrow,
\label{cmean} \end{equation}
where $N_g=N-N_\uparrow-N_\downarrow$ denotes the number of unexcited atoms, satisfying 
$\langle N_g\rangle=(1-\eta_{\rm exc})N
$.
Taking the expectation value, we obtain
\begin{equation}\label{cmeanq}
%\boxed{
\frac{\braket{N_b}}{N}
=
A_0
+
\frac{\eta_{\rm exc}}{2}
(q_\uparrow-q_\downarrow)
\frac{2\langle J_z\rangle}{N\eta_{\rm exc}},
%}
\end{equation}
with
\begin{equation*}
A_0
=
(1-\eta_{\rm exc})q_g
+
\frac{\eta_{\rm exc}}{2}(q_\uparrow+q_\downarrow).
\end{equation*}
The corrected spin signal can therefore be written as
\begin{equation}
%\boxed{
\frac{2\langle J_z\rangle}{N\eta_{\rm exc}}
=
\frac{2}{\eta_{\rm exc}(q_\uparrow-q_\downarrow)}
\left(
A_0-\frac{\braket{N_b}}{N}
\right).
%}
\end{equation}
Plugging in the experimental values, we have
\begin{equation}
%\boxed{
\frac{2\langle J_z\rangle}{N\eta_{\rm exc}}
= 1.2176 - \frac{1}{0.3771} \frac{\braket{N_b}}{N}, \label{Eq_1st}
%}
\end{equation} 
which is used to correct first-order observable $\langle J_{\theta_M} \rangle$ in data analysis.

\subsection{Variance error}

To analyze the error of the observable variance, we decompose the variance of the bright atom number as the average conditional variance and the variance of the conditional mean
\begin{align}
\mathrm{Var}(N_b)
= &~
\mathbb{E}\!\left[
\mathrm{Var}(N_b|N_g,N_\uparrow,N_\downarrow)
\right]
+
\mathrm{Var}
\left(
\mathbb{E}[N_b|N_g,N_\uparrow,N_\downarrow]
\right) \nonumber \\
= &~\braket{\mathrm{Var}(N_b|N_g,N_\uparrow,N_\downarrow)}_{N_g,N_\uparrow,N_\downarrow} + \mathrm{Var}_{N_g,N_\uparrow,N_\downarrow}(\braket{N_b|N_g,N_\uparrow,N_\downarrow})
\end{align}
where $N_g,~N_\uparrow,~N_\downarrow$ describe the conditions.
For fixed $N_g,N_\uparrow,N_\downarrow$, the detection noise is binomial:
\begin{equation}
\mathrm{Var}(N_b|N_g,N_\uparrow,N_\downarrow)
=
N_gq_g(1-q_g)
+
N_\uparrow q_\uparrow(1-q_\uparrow)
+
N_\downarrow q_\downarrow(1-q_\downarrow).
\end{equation}
To simplify the expression, we define
\begin{equation}
\nu_g=q_g(1-q_g),
\qquad
\nu_\uparrow=q_\uparrow(1-q_\uparrow),
\qquad
\nu_\downarrow=q_\downarrow(1-q_\downarrow),
\end{equation}
and
\begin{equation}
\bar v=\frac{v_\uparrow+v_\downarrow}{2}.
\end{equation}
Using
\begin{equation}
N_\uparrow=\frac{N-N_g}{2}+J_z,
\qquad
N_\downarrow=\frac{N-N_g}{2}-J_z,
\end{equation}
we obtain
\begin{equation}
\mathrm{Var}(N_b|N_g,N_\uparrow,N_\downarrow)
=
N\bar v
+
(v_g-\bar v)N_g
+
(v_\downarrow-v_\uparrow)J_z,
\end{equation}
therefore, we have
\begin{equation}
\begin{aligned}
    \mathbb{E}\left[
\mathrm{Var}(N_b|N_g,N_\uparrow,N_\downarrow)
\right]
 = & ~\bar \nu N + (\nu_g - \bar{\nu})\braket{N_g}+(\nu_{\downarrow} - \nu_{\uparrow})\braket{J_z} \nonumber \\
 = & ~\nu_g(1-\eta_{\rm exc})N + \bar{\nu}\eta_{\rm exc}N + (\nu_\downarrow - \nu_\uparrow)\braket{J_z} \nonumber \\
 = & ~q_g(1-q_g)(1-\eta_{\rm exc})N + \frac{\eta_{\rm exc}}{2}[
q_\uparrow(1-q_\uparrow)
+
q_\downarrow(1-q_\downarrow)]N \nonumber \\
 & ~+ (q_\downarrow(1-q_\downarrow) - q_\uparrow(1-q_\uparrow))\braket{J_z}.
\end{aligned}
\end{equation}
The conditional mean is defined by Eq.~(\ref{cmean}) and Eq.~(\ref{cmeanq})
\begin{align}
\mathbb{E}[N_b|N_g,N_\uparrow,N_\downarrow]
 = q_gN_g+q_\uparrow N_\uparrow+q_\downarrow N_\downarrow \nonumber \\
 =  \bar qN
+
(q_g-\bar q)N_g
+
(q_\uparrow-q_\downarrow)J_z.
\end{align}
The constant term $N\bar q$ does not contribute to the variance. Thus,
\begin{equation}
\mathrm{Var}_{N_g,N_\uparrow,N_\downarrow}(N_b)
=
(q_g-\bar q)^2\mathrm{Var}(N_g)
+
(q_\downarrow-q_\uparrow)^2\mathrm{Var}(J_z)
+
2(q_g-\bar q)(q_\downarrow-q_\uparrow)\mathrm{Cov}(N_g,J_z).
\end{equation}
Assuming $\mathrm{Cov}(N_g,J_z)\approx0$, we have
\begin{equation}
\mathrm{Var}_{N_g,N_\uparrow,N_\downarrow}(N_b)
\approx
(q_g-\bar q)^2\mathrm{Var}(N_g)
+
(q_\downarrow-q_\uparrow)^2\mathrm{Var}(J_z).
\end{equation}
For binomial excitation fluctuation,
\begin{equation}
\mathrm{Var}(N_g)=N\eta_{\rm exc}(1-\eta_{\rm exc}).
\end{equation}
Therefore,
\begin{equation}
\mathrm{Var}_{N_g,N_\uparrow,N_\downarrow}(N_b)
\approx
N\eta_{\rm exc}(1-\eta_{\rm exc})
\left(
q_g-\frac{q_\uparrow+q_\downarrow}{2}
\right)^2
+
(q_\downarrow-q_\uparrow)^2
\mathrm{Var}(J_z).
\end{equation}
Combining the two contributions, we obtain
\begin{equation}
% \boxed{
\frac{4\mathrm{Var}(N_b)}{N}
\approx
\eta_{\rm exc}(q_\downarrow-q_\uparrow)^2
\frac{4\mathrm{Var}(J_z)}{\eta_{\rm exc}N}
+  \gamma \frac{2\braket{J_z}}{\eta_{\rm exc}N}+ 
4\sigma^2,
% }
\end{equation}
where
\begin{equation}
\begin{aligned}
\gamma &= 2\eta_{\rm exc} (q_\downarrow(1-q_\downarrow) - q_\uparrow(1-q_\uparrow)), \\
\sigma^2 &= \bigg[(1-\eta_{\rm exc})q_g(1-q_g) +
\frac{\eta_{\rm exc}}{2}
\left(
q_\uparrow(1-q_\uparrow)
+
q_\downarrow(1-q_\downarrow)
\right) +
\eta_{\rm exc}(1-\eta_{\rm exc})
\left(
q_g-\frac{q_\uparrow+q_\downarrow}{2}
\right)^2
\bigg].
\end{aligned}
\end{equation}
Solving for the corrected spin variance,
\begin{equation}
    \begin{aligned}
        \frac{4\mathrm{Var}(J_z)}{N\eta_{\rm exc}} \approx \frac{1}{\eta_{\rm exc}(q_\downarrow - q_\uparrow)^2}(\frac{4\mathrm{Var}(N_b)}{N}-\gamma\frac{2\braket{J_z}}{\eta_{\rm exc}N}-4\sigma^2)
    \end{aligned}
\end{equation}
with the values mentioned above, i.e.,
\begin{equation}
\eta_{\rm exc}=0.92,\qquad
q_g=0.92,\qquad
q_\uparrow=0.82892,\qquad
q_\downarrow=0.0092,
\end{equation}
 we have
\begin{equation}
\begin{aligned}
    \frac{4\mathrm{Var}(J_z)}{\eta_{\rm exc}N}\approx &~1.6176[\frac{4\mathrm{Var}(N_b)}{N}+0.2442\frac{2\braket{J_z}}{\eta_{\rm exc}N}-0.3751]\\
    = &~ 1.6176 \frac{4\mathrm{Var}(N_b)}{N} +0.3950\frac{2\braket{J_z}}{\eta_{\rm exc}N} - 0.6068.
\end{aligned}
\end{equation}
Combining the slope and variance corrections, the corrected phase sensitivity is
\begin{equation}
\xi^2
=
\frac{
\mathrm{Var}(J_z)
}{
\left|
d\langle J_z\rangle/d\phi
\right|^2
}
\approx
\frac{
\mathrm{Var}(N_b)-N\sigma^2
}{
\left|
d\langle N_b\rangle/d\phi
\right|^2
}.
\end{equation}
Therefore, the slope reduction factor cancels in the final corrected sensitivity, while the additive shot-noise floor must be subtracted from the measured variance.

\section{Parameter calibration}
We implement a series of microwave pulses to globally drive our system in the experiment. Each of the microwaves we use (including the preparation pulses, transfer pulses, perturbation pulse, readout pulses and freezing pulses) is calibrated independently in a sparse array, where the atoms are separated by ${\sim}50~\mu\text{m}$ and the interaction between atoms can be neglected here. The coupling strength is therefore derived from the Rabi oscillation of the two-level system.

\begin{figure}
    \centering
    \includegraphics[]{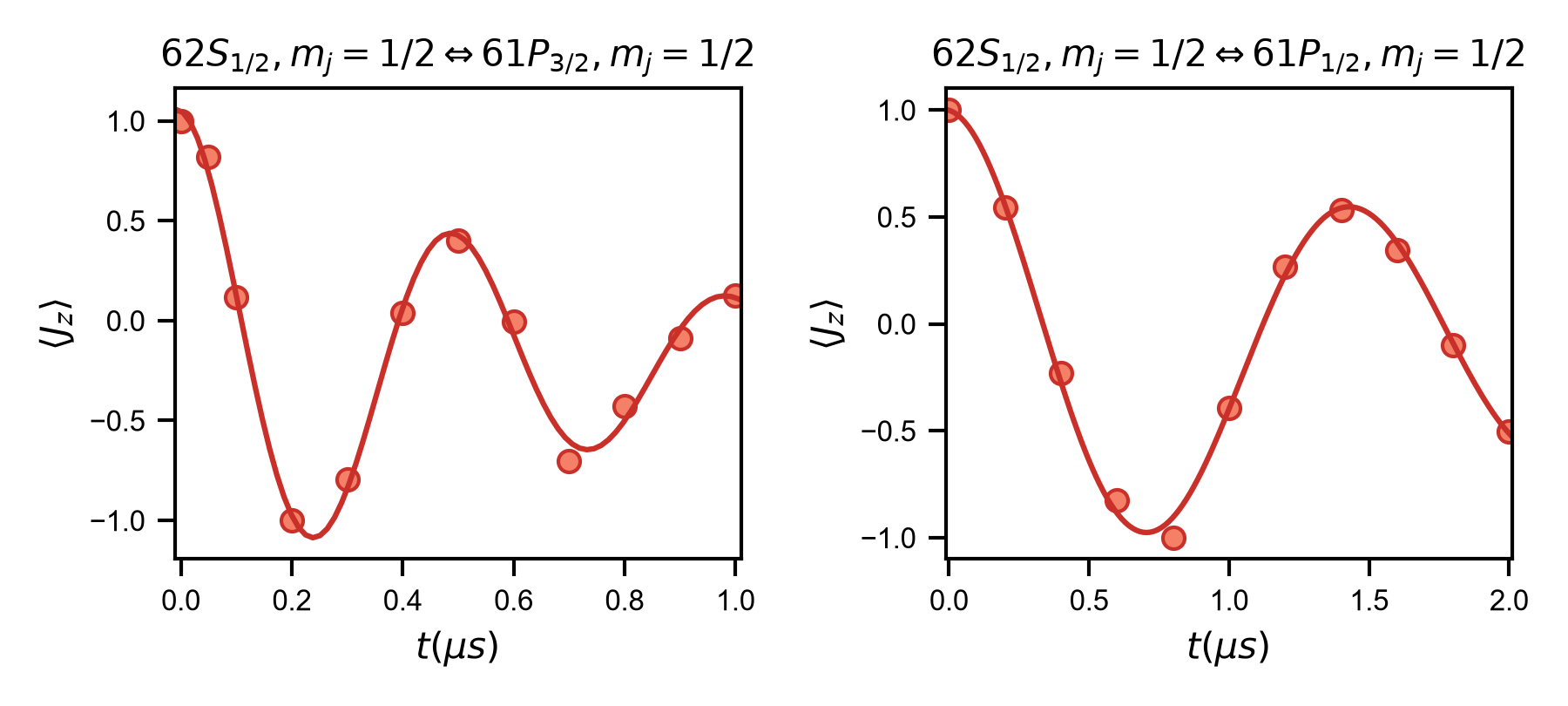}
    \caption{Spin echo experiments on isolated pairs of atoms to calibrate interactions between $|62S_{1/2}, m_j=1/2\rangle$ and $|61P_{3/2},m_j=1/2\rangle$ (a) and $|62S_{1/2}, m_j=1/2\rangle$ and $|61P_{1/2},m_j=1/2\rangle$ (b). Here, $\langle J_z\rangle$ is rescaled. }\label{figS2}
\end{figure}

The interaction strengths are calibrated using a spin-echo Ramsey sequence on a pair of atoms separated by $15~\mu\text{m}$~\cite{Yan2013}. The sequence consists of an initial $\pi/2$ pulse, a free evolution of duration $t$, a refocusing $\pi$ pulse, a second free evolution of duration $t$, and a final $\pi/2$ pulse. The microwave pulses are driven with a Rabi frequency of ${\sim}20~\mathrm{MHz}$, much larger than the interaction strengths, so the interactions can be neglected during the pulses. We perform this calibration for two spin-exchange channels: (a) between $|62S_{1/2}, m_j=1/2\rangle$ and $|61P_{3/2}, m_j=1/2\rangle$, and (b) between $|62S_{1/2}, m_j=1/2\rangle$ and $|61P_{1/2}, m_j=1/2\rangle$. Fitting the data in Fig.~\ref{figS2}(a) and (b) gives spin-exchange strengths of $1.01(1)~\mathrm{MHz}$ and $0.346(2)~\mathrm{MHz}$, respectively.

\section{Dynamic microwave control for signal encoding}

To encode a weak signal $\phi$ between the forward and reversed
evolutions, we apply a detuned microwave pulse that generates
a collective spin rotation
$R_{\theta_G}(\phi)=e^{-i\phi J_{\theta_G}}$, with
$J_{\theta_G}=J_z\cos\theta_G-J_x\sin\theta_G$,
as defined in the main text.

The microwave detuning is implemented through dynamic control
of the microwave phase $\varphi_{\rm MW}(t)$, following the
approach described in our earlier experiment~\cite{huang2026, Huangthesis}. By applying a
time-dependent rotating-frame transformation
$U(t)=e^{i\varphi_{\rm MW}(t)J_z}$, the microwave phase is
removed from the transverse driving term, while the
transformation introduces an additional term
$-i\hbar U^\dagger\dot{U}
=\hbar\dot{\varphi}_{\rm MW}(t)J_z$.
The resulting effective Hamiltonian is

\begin{equation}
H_{\rm MW}(t)=\frac{\hbar}{2}\sum_i
\left[\Delta(t)\sigma_i^z-\Omega(t)\sigma_i^x\right],
\end{equation}
where $\Omega(t)$ is the microwave Rabi frequency and
$\Delta(t)=d\varphi_{\rm MW}(t)/dt$ is the instantaneous
detuning, with the chosen phase convention.

For signal encoding, we introduce a square pulse window
of duration $\tau_G$, during which the Rabi frequency
$\Omega$ and detuning $\Delta$ remain constant.
The detuning is switched from zero to $\Delta$ at the
beginning of the pulse and back to zero at its end.
The corresponding microwave phase evolves as

\begin{equation}
\varphi_{\rm MW}(t)=\varphi_0+
\begin{cases}
0, & t<t_G,\\
\Delta(t-t_G), & t_G\leq t<t_G+\tau_G,\\
\Delta\tau_G, & t\geq t_G+\tau_G.
\end{cases}
\end{equation}
This ensures phase continuity when switching the microwave
frequency. Although the detuning returns to zero after
the encoding pulse, the accumulated phase $\Delta\tau_G$
is retained and must be accounted for in subsequent
microwave pulses addressing the same transition.

During the encoding pulse, the effective Hamiltonian
generates a collective rotation characterized by
\begin{equation}
\theta_G=\arctan\left(\frac{\Omega}{\Delta}\right),
\qquad
\phi=\tau_G\sqrt{\Omega^2+\Delta^2}.
\end{equation}
By varying the microwave detuning and pulse duration, we
control the encoding angle $\theta_G$ and rotation
amplitude $\phi$ independently. The encoding angle is
optimized together with the reversed evolution time $t_2$
and measurement angle $\theta_M$ to maximize the
metrological sensitivity.

\section{Parameter optimization}
\begin{figure}
    \centering
    \includegraphics[]{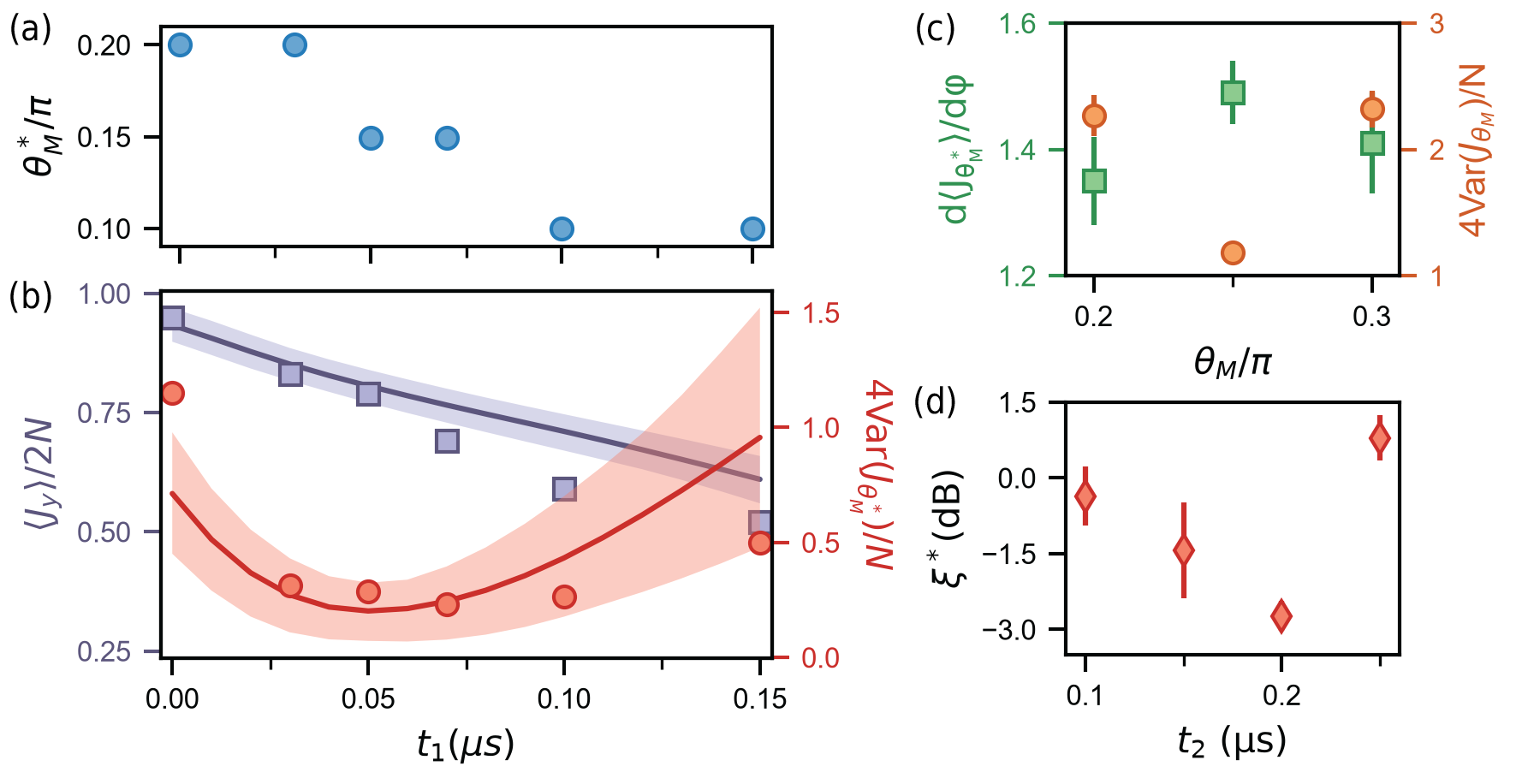}
    \caption{Parameter optimization procedure for one-way (a-b) and time-reversal metrological readout (c-d). (a) The optimal measurement angles $\theta_M$ for each one-way evolution time $t_1$. (b)~The dependence of magnitude $\langle J_y\rangle/(2N)$ (left axis in purple) and variance $4\rm{Var}$$(J_{\theta_M})/N$ (right axis in red) with evolution time $t_1$. The lines are theoretical predictions with the shading of uncertainties.  (c)~Optimization of $\theta_M$ for time-reversal readout under $t_1=0.05~\mu\text{s}, t_2=0.2~\mu\text{s}$. The green squares are acquired from the linear fitting of the response of the encoding phase $\varphi$, while the orange circles are the measured variance under the measurement angle $\theta_M$. (d)~The squeezing parameters after optimizing $\theta_M$ with different evolution time $t_2$ and a fixed $t_1=0.05~\mu\text{s}$. Error bars of the $\langle J_y\rangle/(2N)$ and $4\rm{Var}$$(J_{\theta_M})/N$ are the standard deviation of the mean after 3 repeated experiments. Error bars of the $\text{d}(J_{\theta_M^*})/\text{d}\varphi$ are the standard error of the fitted parameter.}\label{figS1}
\end{figure}

In our experiments for the metrological readout, we need to optimize over various parameters that are used in the readout procedure. For the one-way squeezing, the readout angle $\theta_M$ is optimized for each evolution time $t_1$. Fig.2~(b) in the main text shows the dependence of the variance $4\rm{Var}(J_{\theta_M})/N$ of the measurement angle $\theta_M$ for a specific $t_1$ and we can get the optimal $\theta_M$ for each $t_1$. With the optimized $\theta_M$ [shown in Fig.~\ref{figS1}(a)], the squeezing parameters are determined by the variance and the response magnitude $|J_y|$, as shown in Fig.~\ref{figS1}(b).

For the time-reversal readout, there are more parameters to optimize over, including the reversed evolution time $t_2$, encoding and measurement angles $(\theta_G,\theta_M)$. Numerically, as a guide for experiments, there is a cheaper way to find the optimal parameters. We can write the accessible collective operators in a generic form as $G=n_xJ_x+n_zJ_z$ and $M=m_xJ_x+m_zJ_z$, where the unit vectors $\mathbf n$ and $\mathbf m$ specify the two angles. At fixed $(t_1,t_2)$, the unperturbed trajectories ($\phi=0$) give the output covariance matrix $\Gamma_{ab}=\mathrm{Cov}(J_a,J_b)$, with $a,b\in\{x,z\}$. Small rotations about each encoding axis give the response matrix $C_{ab}=\partial_{\phi_b}\langle J_a\rangle|_{\phi_b=0}$. The squeezing parameter can then be expressed as 
$
\xi^2
=N\,{\mathbf m^T\Gamma\mathbf m}/
{|\mathbf m^TC\mathbf n|^2}.
$
The two angles can therefore be optimized without an angular scan:
$
\xi_{\rm opt}^2
={N^{-1}}{\lambda_{\max}(C^T\Gamma^{-1}C)}
$, where
$
\mathbf m_{\rm opt}\propto\Gamma^{-1}C\mathbf n_{\rm opt},
$ and  $\mathbf n_{\rm opt}$ is the unit eigenvector corresponding to the largest eigenvalue. Scanning $(t_1,t_2)$ then gives the minimum squeezing parameter at each system size and the scaling shown in Fig.~1(c) of main text. In the parameter regime studied here, the optimal encoding angle $\theta_G$ is found to be independent of $t_2$. This simplifies our experimental optimization processes: we can first use the one-way optimization strategies to get the $\theta_G$ at fixed $t_1$, and then optimize $t_2$ and $\theta_M$. Fig.~\ref{figS1}(c) shows the optimization for $\theta_M$ with $\theta_G=0.15\pi$ which is determined by this method, leading to the result of the squeezing parameters with scanning $t_2$ in Fig.~\ref{figS1}(d). 
The same parameter optimization is applied to each system size in Fig.~3(g), which we scan $\theta_M, t_1$, and $t_2$ and find the optimized squeezing parameter for each $N$.

% \bibliography{ref}
%apsrev4-2.bst 2019-01-14 (MD) hand-edited version of apsrev4-1.bst
%Control: key (0)
%Control: author (72) initials jnrlst
%Control: editor formatted (1) identically to author
%Control: production of article title (-1) disabled
%Control: page (0) single
%Control: year (1) truncated
%Control: production of eprint (0) enabled
%